\documentclass[conference]{IEEEtran}
\IEEEoverridecommandlockouts
\usepackage{cite}
\usepackage{amsmath,amssymb,amsfonts}
\usepackage{algorithm}
\usepackage{algorithmic}
\usepackage{graphicx}
\usepackage{textcomp}
\usepackage{array}
\usepackage{comment}
\usepackage{xcolor,soul}
\usepackage{float}
\usepackage{stfloats}
\usepackage{url}
\def\BibTeX{{\rm B\kern-.05em{\sc i\kern-.025em b}\kern-.08em
    T\kern-.1667em\lower.7ex\hbox{E}\kern-.125emX}}
\DeclareUnicodeCharacter{2212}{-}

\makeatletter
\def\ps@IEEEtitlepagestyle{%
  \def\@oddhead{\parbox[t]{\textwidth}{\raggedright\footnotesize 2026 29th International Conference on Computer and Information Technology (ICCIT)\\18-20 December 2026, Cox's Bazar, Bangladesh}\hfil}%
  \def\@evenhead{\@oddhead}%
  \def\@oddfoot{\parbox[b]{\textwidth}{\raggedright\footnotesize 979-8-3195-0171-4/26/\$31.00~\copyright2026 IEEE}\hfil}%
  \def\@evenfoot{\@oddfoot}}
\makeatother

\begin{document}
\pagestyle{empty} % no page numbers

\title{Toward Resilient Network Security: A Deep Learning Approach to Predicting DDoS-Induced Server Downtime}

\author{\IEEEauthorblockN{Md Toufiqur Rahman\IEEEauthorrefmark{1}, Ahsan Habib\IEEEauthorrefmark{1}, Kumudu S. Munasinghe\IEEEauthorrefmark{2}, and Md Farhad Hossain\IEEEauthorrefmark{2}}
\IEEEauthorblockA{\IEEEauthorrefmark{1}Department of Electrical and Electronic Engineering, Bangladesh University of Engineering and Technology}
\IEEEauthorblockA{\IEEEauthorrefmark{2}School of Information Technology and Systems, University of Canberra, ACT 2617, Australia\\
Email: toufiqur.eee.buet@gmail.com, kumudu.munasinghe@canberra.edu.au, mdfarhad.hossain@canberra.edu.au}}

\maketitle

\begin{abstract}
Distributed Denial-of-Service (DDoS) attacks can overwhelm servers with malicious traffic and cause sudden downtime that is difficult to anticipate with conventional monitoring. We propose a deep learning framework that identifies, from short windows of server and network monitoring data, attack conditions that lead to server downtime. Rather than relying on public datasets, we built a physical testbed -- an Apache2 web server on a Raspberry Pi -- and generated our own dataset of benign (TCP, UDP, and HTTP) and UDP-flood DDoS traffic using the Low Orbit Ion Cannon (LOIC) tool, with server and network performance monitored by PRTG. We propose a hybrid model that combines transformer-based self-attention with a bidirectional long short-term memory (BiLSTM) network. Under window-level five-fold cross-validation, the model outperforms CNN, CNN-LSTM, BiLSTM, and Transformer baselines, with 95.4\% accuracy and 93.7\% precision. Under the session-independent cross-validation, it still achieves the highest F1-score among the compared models, with 87.2\% accuracy.
\end{abstract}


\section{Introduction}
Distributed denial-of-service (DDoS) attacks remain a persistent threat to the availability of online services: attackers flood a target with UDP, TCP SYN, or application-layer HTTP traffic to exhaust server and network resources, increasingly using compromised IoT devices as botnets to amplify attack volume. The resulting downtime is costly -- IT network outages were estimated to cost North American organizations over \$700 billion in 2020 \cite{CiscoServ2020} -- and sustained attack-driven overload can even cause permanent hardware damage when cooling is affected \cite{Anwar2014}. This motivates approaches that recognize, from routine monitoring data, when attack traffic is driving a server toward downtime, so that administrators can intervene before service is lost.

Most prior work on DDoS defense classifies malicious traffic at the packet or flow level, typically on public datasets. Comparatively little work predicts the service-level outcome of an attack -- whether the server will actually go down -- from monitoring data collected on a physical system under live attack. This paper addresses that gap through the following contributions:

\begin{itemize}
  \item \textbf{Testbed and Public Dataset}: We build a physical testbed -- an Apache2 web server on a Raspberry Pi -- and generate a dataset of benign (TCP, UDP, and HTTP) and UDP-flood DDoS traffic using LOIC, monitored via PRTG; the 31-session dataset is publicly released.
  \item \textbf{Downtime-Oriented Formulation}: Rather than classifying packets or flows, we predict whether an attack drives the server into downtime, jointly from host (CPU) and network (latency, packet loss, traffic) indicators.
  \item \textbf{Hybrid Model and Evaluation}: We adapt a lightweight hybrid of transformer-based self-attention and BiLSTM to short monitoring windows, evaluate it under both window-level and session-independent cross-validation, and show that this attention-plus-bidirectional design achieves the highest F1-score among 15 evaluated models.
\end{itemize}

The remainder of this paper is organized as follows. Section II reviews related work, Section III describes the testbed, dataset, and proposed model, Section IV presents the experimental setup, Section V discusses the results, and Section VI concludes the paper.

\section{Related Work}

\begin{figure}[t]
    \centering
    \includegraphics[width=0.75\columnwidth]{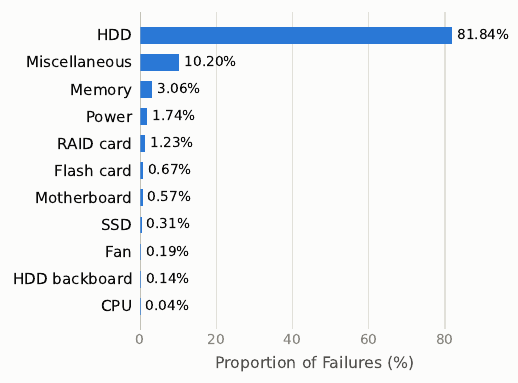}
    \caption{Common causes of server downtime (data source: Wang \textit{et al.} \cite{b1-stat}).}
    \label{fig1}
\end{figure}

Hardware failures remain a substantial contributor to the unreliability of large-scale IT infrastructure. Statistical analysis of failure and recovery patterns across large fleets of data center servers shows that HDDs are the dominant cause of unanticipated server breakdowns (Fig. \ref{fig1}) \cite{b1-stat}, motivating sustained research on component-level failure prediction.

Early studies established the empirical foundations of failure-rate analysis in large-scale computing systems \cite{10-1}, while others characterized failure mechanisms specific to flash memory and SSDs \cite{16-1}. For HDDs specifically, prediction methods have progressed from parametric statistical models \cite{parametric1} to classical machine learning approaches such as classification and regression trees \cite{ml1}, and further to deep learning architectures including recurrent neural networks \cite{Sun2019, RNN-1}, transfer learning \cite{Transfer1}, and GRU-based models \cite{gru1}. Collectively, these works predict failure of a specific hardware component from internal device telemetry collected over extended operating periods, rather than service-level downtime induced by external network traffic.

A separate body of work addresses DDoS detection and network anomaly identification, particularly for IoT environments. Foundational datasets and taxonomies for realistic DDoS traffic \cite{cics2019} underpin much of this research. Convolutional recurrent autoencoders have been proposed to detect novel attacks without labeled data \cite{cra}, and broader evaluations compare multiple machine learning algorithms for IoT anomaly detection \cite{ddos-ml1}. Multi-model approaches, including multi-CNN fusion for industrial IoT \cite{ddos-dl6}, further improve detection accuracy, and most recently, multi-stage adversarial defenses have been proposed to harden online DDoS detectors against evasion attempts in IoT settings \cite{Beshah2025}. These works classify traffic as benign or malicious in real time but do not predict the resulting server downtime, and most rely on existing public datasets rather than traffic collected from a physical system under live attack.

Neither literature directly predicts the server downtime that DDoS attacks induce, using empirically collected data. Hybrid architectures combining convolutional, recurrent, or attention layers are well established for attack detection \cite{cra, ddos-dl6}, and we do not claim the Transformer--BiLSTM combination itself as a fundamental novelty; our contribution lies in applying it to service-level downtime prediction from joint host and network monitoring data collected on a physical testbed, and in evaluating it on sessions unseen during training.

\begin{figure*}[t]
    \centering
    \includegraphics[scale= .40]{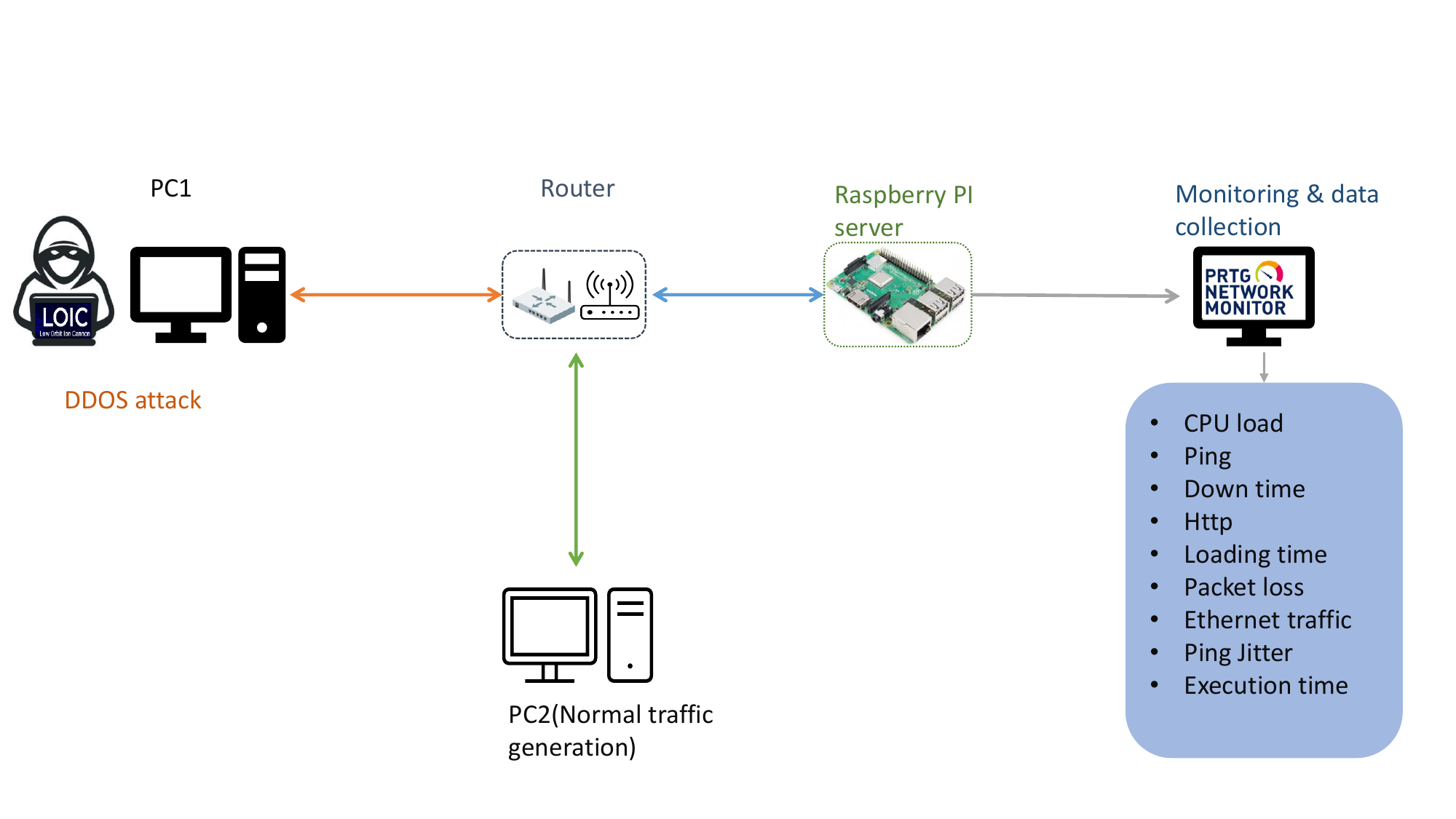}
    \caption{Block diagram of the experimental setup.
    \label{fig2}}
\end{figure*}

\section{Methodology}

\subsection{Experimental Testbed}

We evaluate server behavior under DDoS attack using a Raspberry Pi running Ubuntu Linux Server 22.04 LTS and hosting a website via the Apache2 web server, chosen for its ability to manage large traffic volumes with minimal configuration. The testbed monitors per-core CPU utilization (four cores), memory, disk, and network interface (wlan0, eth0) statistics throughout each session, alongside ping, downtime, HTTP response time, packet loss, Ethernet traffic, and ping jitter.

As shown in Fig. \ref{fig2}, the setup comprises two personal computers, PC1 and PC2, connected to the Raspberry Pi server through a router: PC1 generates DDoS attack traffic and PC2 generates benign traffic. Server and network performance are monitored using the PRTG Network Monitor, which supports SNMP, WMI, and packet-sniffing-based monitoring and exposes utilization, bandwidth, and performance statistics through a web-based interface accessible from any location.

\subsection{Dataset Generation and Labeling}

DDoS attack traffic is generated using the Low Orbit Ion Cannon (LOIC), an open-source network stress-testing tool capable of flooding a target server with TCP, UDP, and HTTP traffic until it becomes overwhelmed and unresponsive to legitimate requests. In this study, all attack sessions use LOIC UDP floods, while benign sessions carry legitimate TCP, UDP, or HTTP traffic. PRTG monitors round-trip time (RTT) and ping jitter throughout each session; lower jitter indicates more stable network performance, while higher jitter reflects greater latency variation and an increased likelihood of packet loss.

\begin{figure*}[t]
    \centering
    \includegraphics[width=0.65\textwidth]{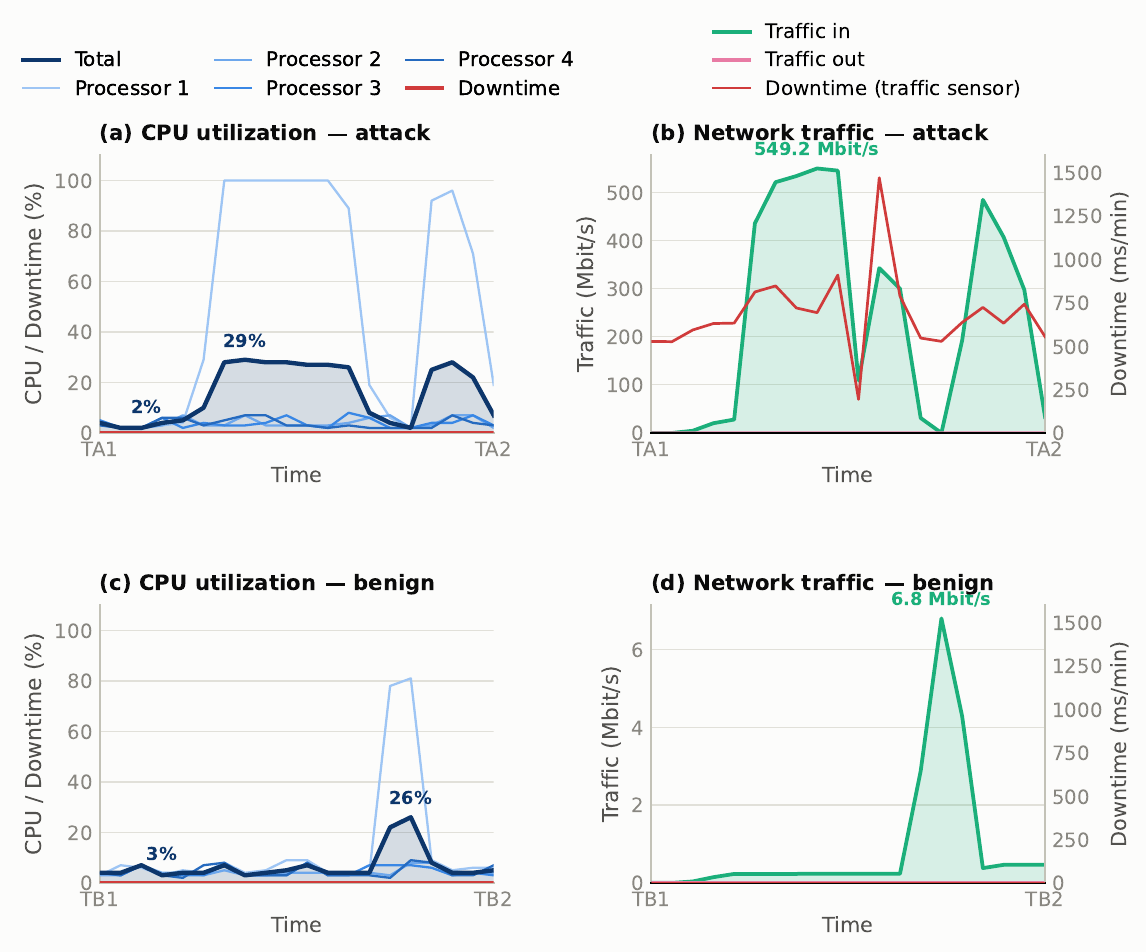}
    \caption{CPU utilization and network traffic over a representative 20-minute window: (a)--(b) attack session ($T_{A1}$--$T_{A2}$), (c)--(d) benign session ($T_{B1}$--$T_{B2}$).}
    \label{fig4}
\end{figure*}

We collected 31 sessions, each lasting 30 minutes to 2.5 hours, and labeled each as benign if no service failure occurred or malignant if the attack resulted in server downtime, yielding 16 benign (9 TCP, 3 UDP, and 4 HTTP) and 15 malignant (UDP flood) sessions. Fig.~\ref{fig4} compares CPU utilization and network traffic over representative 20-minute windows of an attack session (a)--(b) and a benign session (c)--(d). During the attack, inbound traffic bursts to 549.2\,Mbit/s and the downtime channel spikes to 1470.6\,ms, whereas benign traffic peaks at only 6.8\,Mbit/s with zero downtime, although peak CPU load is similar (29\% vs.\ 26\%). This indicates that the service degrades mainly through network-path saturation rather than sustained compute load. The complete 31-session dataset is publicly available via IEEE DataPort \cite{DataPort2026}. The source code for all experiments is openly available at \url{https://github.com/Toufiq-Rahman/ddos-downtime-prediction}.

\subsection{Feature Extraction and Preprocessing}

\begin{figure}[t]
    \centering
    \includegraphics[width=\columnwidth]{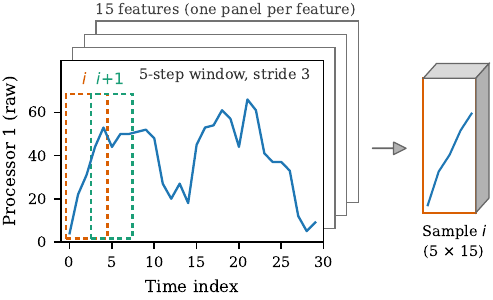}
    \caption{Data preprocessing scheme.}
    \label{fig6}
\end{figure}

Each session is monitored across 15 features -- aggregate and per-core CPU utilization (five), the SNMP downtime channel, ping time, packet loss, HTTP loading time, and total, inbound, and outbound traffic volume and speed (six) -- and segmented into 5-minute frames using a rolling window shifted by 3 units, as illustrated in Fig. \ref{fig6}. For the $i$th sample, the window is defined as
\[ \text{Sample}[i] = \text{Data}[i : i+4], \]
and for the $(i{+}1)$th sample as
\[ \text{Sample}[i{+}1] = \text{Data}[i{+}3 : i{+}7], \]
where $\text{Data}$ is the full session record and each bracketed pair gives the inclusive start and end index of that window. Windows are formed within each session only, so no window spans two sessions, and each window inherits the label of its session. Feature standardization statistics are computed on the training folds only and then applied to the corresponding test fold.

\begin{figure}[t]
    \centering
\includegraphics[width=\columnwidth]{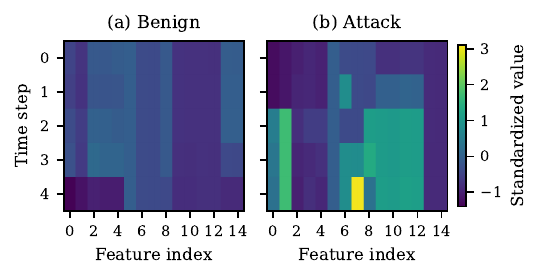}
    \caption{Per-class standardized feature heatmaps (time steps $\times$ features) on a shared color scale: (a) benign, (b) attack.}
    \label{fig7}
\end{figure}

This procedure yields 587 samples of shape $[5, 15]$: 409 benign and 178 attack. Fig.~\ref{fig7} shows the resulting per-class feature heatmaps (each row a time step, each column a feature); the marked contrast in temporal intensity between benign and attack samples indicates that the extracted features carry discriminative signal for the downstream classification task.

\subsection{Proposed Model Architecture}

\begin{figure*}[t]
    \centering
    \includegraphics[width=\columnwidth]{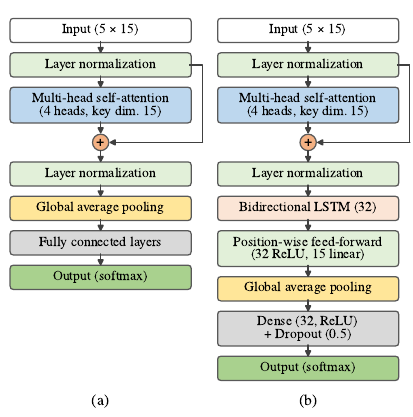}
    \caption{Model architecture: (a) Transformer model, and (b) Proposed model.}
    \label{fig9}
\end{figure*}

Fig. \ref{fig9} shows the proposed architecture, which combines a transformer-based self-attention mechanism with a bidirectional LSTM (BiLSTM) layer to capture, respectively, cross-feature dependencies within a time step and long-range dependencies across time steps.

The input is a $(5, 15)$ tensor representing five time steps of 15 monitored features. The input is layer-normalized and passed to a multi-head self-attention layer (four heads, key dimension 15), which computes attention scores between feature pairs as
\[ \text{Attention}(Q, K) = \text{Softmax}\left(\frac{QK^T}{\sqrt{d_k}}\right), \]
where $Q$ and $K$ are the query and key matrices and $d_k$ is the key dimension; these scores weight a sum over the value matrix $V$, letting each of the four heads independently attend to a different aspect of the input. The attention output is added to its input through a residual connection and layer-normalized again.

The attention output passes to a BiLSTM layer with 32 units, which processes the sequence in both directions and concatenates the forward and backward hidden states at each time step to capture dependencies from both past and future context. A position-wise feed-forward network (32 ReLU and 15 linear units), shared across time steps, then processes each time step independently to learn higher-level, non-linear feature representations. Global average pooling reduces the resulting tensor to a 1D representation, which passes through a fully connected ReLU layer (32 units), dropout (rate 0.5), and a final softmax layer to produce the benign/attack class probabilities.

\section{Experimental Setup}

\subsection{Training Configuration}

The model is implemented in PyTorch and trained with the Adam optimizer (learning rate 0.001) and categorical cross-entropy loss for up to 50 epochs with a batch size of 32, using early stopping (patience of 10 epochs) to restore the best-performing weights and mitigate overfitting. 

\subsection{Evaluation Protocols}

We evaluate generalization under two protocols. (i) \textit{Window-level five-fold cross-validation}: windows are pooled and randomly split into five folds; since consecutive windows overlap and windows of one session can fall into different folds, this protocol may be optimistic. (ii) \textit{Session-independent five-fold cross-validation}: the 31 sessions are split into five class-stratified folds, so all windows of a session stay in one fold. Here, each fold uses a freshly initialized model, standardization fitted on the training sessions, and early stopping on three held-out training sessions; results are averaged over three seeds (15 runs).

\section{Results and Discussion}

\subsection{Window-Level Performance}

Table \ref{tab:perf} compares the proposed model against CNN (ResNet), CNN-LSTM, BiLSTM, and Transformer baselines under window-level cross-validation. The proposed model achieves the highest scores on all four metrics -- 95.4\% accuracy, 93.7\% precision, 92.0\% recall, and 92.6\% F1-score -- outperforming the strongest individual baseline (Transformer, 91.3\% F1-score) by 1.3 points and the weakest (CNN-ResNet, 88.7\% F1-score) by 3.9 points, indicating that combining self-attention with bidirectional temporal modeling captures failure-relevant patterns that neither mechanism captures alone.

\begin{table*}[t]
\footnotesize
\centering
\caption{Model Performance and Parameter Count (Window-Level Five-Fold CV)}
\label{tab:perf}
\begin{tabular}{|l|l|l|l|l|l|}
\hline
Model      & Accuracy             & Precision            & Recall                & F1-Score               & Total Params \\ \hline
CNN (ResNet) & 0.934 ± 0.029 & 0.939 ± 0.056 & 0.841 ± 0.053 & 0.887 ± 0.052 & 44354 \\ \hline
CNN-LSTM   & 0.936 ± 0.033 & 0.919 ± 0.050 & 0.871 ± 0.084 & 0.893 ± 0.058 & 19842 \\ \hline
BiLSTM     & 0.933 ± 0.013 & 0.899 ± 0.024 & 0.882 ± 0.044 & 0.890 ± 0.022 & 12418 \\ \hline
Transformer & 0.935 ± 0.033 & 0.905 ± 0.057 & 0.910 ± 0.039 & 0.913 ± 0.043 & 4433 \\ \hline
Proposed   & 0.954 ± 0.039 & 0.937 ± 0.073 & 0.920 ± 0.061 & 0.926 ± 0.063 & 19296 \\ \hline
\end{tabular}
\end{table*}

\subsection{Session-Independent Performance}

Table \ref{tab:session} reports the session-independent results. For a fair comparison, we also re-ran the window-level protocol using the same training procedure (normalization fitted on the training set, a freshly initialized model in each fold, and early stopping on held-out sessions); under this setting, the proposed model achieves 91.4\% accuracy and 86.2\% F1-score. Keeping sessions apart lowers accuracy by a further 4--5 points (4.2 for the proposed model), because overlapping windows and session-specific patterns are no longer shared between training and test data, each fold trains on only about 25 sessions, and the sessions differ in duration and traffic type, which also increases fold-to-fold variability. The proposed model still ties BiLSTM for the highest accuracy (87.2\%) and achieves the highest recall (82.3\%) and F1-score; high recall matters for early warning, where a missed attack is costlier than a false alarm.

\begin{table*}[t]
\footnotesize
\centering
\caption{Model Performance under Session-Independent Five-Fold CV (Mean $\pm$ Std over 15 Runs)}
\label{tab:session}
\begin{tabular}{|l|l|l|l|l|l|}
\hline
Model & Accuracy & Precision & Recall & F1-Score & Total Params \\ \hline
CNN (ResNet) & 0.844 ± 0.076 & 0.804 ± 0.187 & 0.718 ± 0.144 & 0.739 ± 0.112 & 44354 \\ \hline
CNN-LSTM & 0.864 ± 0.063 & 0.853 ± 0.167 & 0.720 ± 0.113 & 0.766 ± 0.093 & 19842 \\ \hline
BiLSTM & 0.872 ± 0.062 & 0.848 ± 0.156 & 0.748 ± 0.115 & 0.783 ± 0.097 & 12418 \\ \hline
Transformer & 0.863 ± 0.078 & 0.842 ± 0.147 & 0.719 ± 0.232 & 0.739 ± 0.207 & 4433 \\ \hline
Proposed & 0.872 ± 0.071 & 0.801 ± 0.156 & 0.823 ± 0.134 & 0.798 ± 0.114 & 19296 \\ \hline
\end{tabular}
\end{table*}

\subsection{Comparison with Additional Models}

We further evaluated ten additional models under the same protocol: LSTM, GRU, two-layer BiLSTM, TCN, MLP, random forest, extra trees, gradient boosting, logistic regression, and SVM. None exceeded 78.2\% F1-score, so the proposed attention-plus-bidirectional design achieves the highest F1-score among all 15 models, while models with only one of the two components perform worse. Retraining without the SNMP downtime channel gives comparable results (86.1\% accuracy), so the model does not rely on this feature.

\subsection{Effect of Feature Dimensionality}

To assess robustness to dimensionality reduction, we evaluate the proposed model on principal component analysis (PCA) representations of the input features at 3, 5, 7, and 9 components (Table \ref{tab:pca}). Performance improves with additional components up to PCA(7) (90.5\% accuracy, 84.8\% F1-score), after which PCA(9) yields no further gain, indicating that seven components capture most of the discriminative variance present in the original 15-feature representation.

\begin{table}[t]
\centering
\footnotesize
\setlength{\tabcolsep}{3pt}
\caption{Proposed Model Performance on Extracted Features}
\label{tab:pca}
\begin{tabular}{|l|l|l|l|l|}
\hline
Feature & Accuracy & Precision & Recall & F1-Score \\ \hline
PCA(3) & 0.863 ± 0.030 & 0.797 ± 0.080 & 0.760 ± 0.062 & 0.775 ± 0.046 \\ \hline
PCA(5) & 0.903 ± 0.016 & 0.848 ± 0.034 & 0.838 ± 0.049 & 0.842 ± 0.028 \\ \hline
PCA(7) & 0.905 ± 0.015 & 0.845 ± 0.040 & 0.852 ± 0.044 & 0.848 ± 0.024 \\ \hline
PCA(9) & 0.905 ± 0.017 & 0.869 ± 0.073 & 0.823 ± 0.066 & 0.841 ± 0.027 \\ \hline
\end{tabular}
\end{table}

\subsection{Scope of the Study}

The model flags downtime-prone attack conditions from five-minute windows rather than forecasting the exact outage time; since labels are assigned per session, prediction lead time is not measured here. All attack sessions are UDP floods from a single Raspberry Pi server, so other attack types and larger servers remain to be evaluated.

\section{Conclusion and Future Work}

In this paper, we have developed a hybrid Transformer-BiLSTM framework for identifying attack conditions that lead to DDoS-induced server downtime, trained on a publicly available dataset collected from a physical testbed under live attack. The proposed model has outperformed CNN, CNN-LSTM, BiLSTM, and Transformer baselines under window-level cross-validation and has retained the highest F1-score under session-independent cross-validation, with 87.2\% accuracy on unseen sessions, indicating that it can support administrators in taking proactive mitigation measures before an outage fully develops.

Future work will add per-event downtime onset labels to measure prediction lead time, and will extend the dataset with more sessions, additional servers, and further attack types (TCP SYN, HTTP, botnet, and amplification floods). We also plan to collect millisecond-resolution data for spectrogram-based features, and to package the model as an API that alerts administrators in real time.

\end{document}